\documentclass[aps,prx,reprint,superscriptaddress,amsmath,amssymb,longbibliography,floatfix]{revtex4-2}
\usepackage{graphicx,booktabs}
\usepackage[colorlinks=true,linkcolor=blue,citecolor=blue,urlcolor=blue]{hyperref}
\newcommand{\E}{\mathbb E}

\newcommand{\F}{\mathbb F}
\newcommand{\dd}{\mathrm d}

\newcommand{\tr}{\operatorname{tr}}
\newcommand{\diag}{\operatorname{diag}}
\newcommand{\curl}{\nabla\times}
\newcommand{\ip}[2]{\langle #1,#2\rangle}
\newcommand{\norm}[1]{\left\|#1\right\|}
\newcommand{\ket}[1]{|#1\rangle}
\newcommand{\st}{\mathcal S}
\newcommand{\claim}[1]{\par\medskip\noindent\textbf{#1.}\enspace}
\newcommand{\pf}{\par\noindent\emph{Proof.}\enspace}
\newcommand{\done}{\hfill$\square$\par}
\newcommand{\arx}[1]{\href{https://arxiv.org/abs/#1}{arXiv:#1}}
\newcommand{\artdoi}[2]{\href{https://doi.org/#1}{#2}}
\begin{document}
\title{Copy complexity of nonlinear energy transfer in a three-dimensional fluid}
\author{Chuang-Chao Ye}
\affiliation{Origin Quantum Computing Technology (Hefei) Co., Ltd., Hefei, China}
\author{Teng-Yang Ma}
\affiliation{Origin Quantum Computing Technology (Hefei) Co., Ltd., Hefei, China}
\author{Zhao-Yun Chen}
\email[Corresponding author, ]{chenzhaoyun@iai.ustc.edu.cn}
\affiliation{Institute of Artificial Intelligence, Hefei Comprehensive National Science Center, Hefei, China}
\date{December 13, 2026}
\begin{abstract}
We determine the number of copies of a quantum amplitude state needed to estimate energy transfer for a family of smooth, divergence-free initial data for the three-dimensional Navier--Stokes equations. The flow is unforced, the periodic box is fixed, and all initial fields have the same kinetic energy. For $N$ cells and an unknown common amplitude parameter, estimating normalized vortex stretching or filtered energy flux to additive accuracy $\epsilon$ requires $\Theta(\epsilon^{-2}+\sqrt{N}/\epsilon)$ copies of the amplitude state in the worst case. Any two specified inputs whose outputs differ by more than $2\epsilon$ can be distinguished with $O(\epsilon^{-2})$ copies. The additional cost arises from mixtures of inputs with correlated signs. Single-copy measurements attain the optimal rate even when joint measurements are allowed. The bounds extend to short time averages of the flux for every Leray--Hopf solution. For finite-range observables of phase-encoded fields, we relate the exponent of $N$ to the number of accessible phase factors needed to generate the relevant Walsh characters. When only the signs are unknown, the copy count grows logarithmically in $1/\epsilon$ for $1/N\le\epsilon\le N^{-1/2}$ and saturates at order $N\log N$ for finer accuracy. The same rate holds when an unknown amplitude affects only the encoding. We also give a finite-family optimization problem and a spectral criterion for predicting scalar outputs.
\end{abstract}
\maketitle

\section{Introduction}
An estimator receives independent copies of the amplitude state of an unknown velocity field and must predict a scalar observable. Two fields with nearly identical input states but widely separated outputs give a lower bound on the required number of copies. Such pairs arise, for example, from instabilities in ideal fluid flow \cite{ameri}.

For the family studied here, the instantaneous energy transfer is Lipschitz in the trace distance between input states, with a constant independent of spatial resolution. Nevertheless, the number of copies required at fixed accuracy grows with the number of cells. To see why, we construct two distributions on the initial fields with identical one-sign and two-sign marginals but different third moments. Their mean energy transfers differ, yet the corresponding mixtures of quantum states remain close until enough copies are available to resolve these correlations.

The information-theoretic starting point is the three-fold intersection problem of Caro, Naik, and Slote \cite{cns}. In their example, a constant-error test can require a number of copies proportional to the square root of the domain size, even when a few classical queries suffice. Their proof compares ensembles that agree on strings without repeated addresses. Another approach to quantum testing uses independent regions and Poissonization \cite{naik}. At small $\epsilon$, bounding the probability of a repeated address alone loses the dependence on the bias of the signs. We keep the repeated addresses and construct purifications whose overlap depends on both this bias and the number of visits to each region. The resulting lower bound matches the copy count of an explicit measurement for each interaction order.

Precision below $N^{-1/2}$ poses a different question when the only unknowns are discrete signs. At the finest resolutions, estimating one scalar average can cost as many copies, up to constants, as recovering all observable signs. We prove this by restricting the local functional to a sum of isolated binary variables and bounding the characteristic function of its estimation error. An estimator that corrects for missing observations attains the same rate.

We realize the three-factor problem using a physical velocity field, a smooth spatial filter, and the ordinary quadratic advection term. Vortex stretching and strain interactions are closely related to energy transfer across filtering scales \cite{johnson,johnson2}. We exploit reflection symmetries to isolate a single cubic coefficient and use a variational construction to prove it is nonzero. A relative energy estimate uniform in the number of cells extends this reduction to short time averages. Neither preparing a final state nor reconstructing a velocity field is required.

\section{Physical task and results}

The domain is the unit three-torus with unit volume. The equations and the flux convention are
\begin{align}
 \partial_T u+(u\cdot\nabla)u+\nabla p&=\nu\Delta u,\label{eq:NS}\\
 \nabla\cdot u&=0,\nonumber\\
 E_\ell(u)&=\tfrac12\norm{G_\ell u}_2^2,\nonumber\\
 \Pi_\ell(u)&=\ip{G_\ell u}{G_\ell[(u\cdot\nabla)u]} .
 \label{eq:flux}
\end{align}
Here $G_\ell$ is convolution by the periodization of $\ell^{-3}G(x/\ell)$ for a fixed, smooth, radial, nonnegative filter $G$ supported in the unit ball with integral one. The flux is positive for energy leaving the resolved field through advection. Write $\omega=\curl u$ and
\begin{equation}
 \st(u)=\int\omega\cdot(\omega\cdot\nabla)u\,\dd x .
\end{equation}
All fields below are real. The Hilbert space of amplitudes uses the complexification of the real velocity basis.

Divide the box into $N=L^3$ cells of side $d=1/L$. In one unit reference cell we construct four real orthonormal divergence-free profiles $R,A,B,C$ with compact support. For cell $i$ centered at $r_i$, use $y=(x-r_i)/d$ and set
\begin{align}
 u_0(x)&=R(y)+\alpha X_i A(y)+\beta Y_i B(y)+Z_i C(y),
 \label{eq:field}\\
 \alpha&=\sqrt{1+t},\quad\beta=\sqrt{1-t},\quad
 1/4\le t\le1/2 .\nonumber
\end{align}
The unknown $t$ is a common amplitude parameter. The $3N$ signs $X_i,Y_i,Z_i$ are arbitrary. All these fields have $\norm{u_0}_2=2$. The known profile $R$ is part of the fluid. The input in the orthonormal cell basis is
\begin{align}
 \ket{\psi}&=\frac1{2\sqrt N}\sum_i\ket i
 \big(\ket0+\alpha X_i\ket1+\beta Y_i\ket2+Z_i\ket3\big).
 \label{eq:input}
\end{align}
A normalized basis function in a cell carries a factor $d^{-3/2}$. Its coefficient in the expansion of $u_0$ therefore carries a factor $d^{3/2}=N^{-1/2}$ before normalization by $\norm{u_0}_2$. The known profile $R$ fixes the relative sign of the three unknown components. Without $R$, reversing all three signs in every cell would leave the pure-state density matrix unchanged while reversing the instantaneous cubic transfer.

Access consists of $m$ independent copies of Eq.~\eqref{eq:input}, with arbitrary joint quantum operations and measurement. Neither the inverse preparation nor a point-value oracle is available. For an output $J$, let $m_*(J,\epsilon)$ be the smallest worst-case copy count for absolute error at most $\epsilon$ with success probability at least $2/3$. Input-independent processing is unrestricted in this definition.

\claim{Theorem 1 (three-dimensional transfer)}
There are fixed profiles, $S_*>0$, and for every sufficiently small fixed $\eta>0$ a number $C_\eta>0$ such that
\begin{align}
 \frac{d^3}{S_*}\st(u_0)
 &=\frac d{C_\eta}\Pi_{\eta d}(u_0)=F,\label{eq:reduction}\\
 F&=\frac{\sqrt{1-t^2}}N\sum_i X_iY_iZ_i.\nonumber
\end{align}
For $\nu=d^2$, define the normalized flux over a physical window of duration $\tau d$ by
\begin{equation}
 J_\tau=\frac{1}{C_\eta \tau}\int_0^{\tau d}
             \Pi_{\eta d}(u(T))\,\dd T,\qquad J_0=F .
 \label{eq:window}
\end{equation}
For each such fixed $\eta$ there is a constant $c_\eta>0$ such that for all sufficiently large $N$, sufficiently small $\epsilon>0$, and $0\le\tau\le c_\eta\epsilon$,
\begin{equation}
 m_*(J_\tau,\epsilon)=
 \Theta\!\left(\epsilon^{-2}+\frac{\sqrt N}{\epsilon}\right).
 \label{eq:copies}
\end{equation}
The guarantee holds for every Leray--Hopf solution. Single-copy measurements suffice. Any two specified candidates with an output gap exceeding $2\epsilon$ can be distinguished using $O(\epsilon^{-2})$ copies. Constants may depend on $\eta$ and the profiles but are independent of $N,\epsilon,\tau$.

One can equivalently supply amplitudes in any other fixed orthonormal coordinates on the same subspace if the change of basis has no query cost. A truncation of those coordinates changes the encoding and requires a separate error estimate.

At the stated viscosity, the initial box Reynolds number based on the root mean square speed is $2L^2$, and the corresponding cell Reynolds number is $2L$. At fixed accuracy the second term in Eq.~\eqref{eq:copies} scales as the box Reynolds number raised to the power $3/4$. As $L$ increases, the initial profiles occupy smaller cells and the physical observation time $\tau d$ decreases. The bounds describe transfer on this local time scale and leave open the cost of predicting a later dissipation maximum for a fixed initial field.

\section{From vortex stretching to signs}
\subsection{A nonzero cubic coefficient}

Use Cartesian coordinates $(x,y,z)$ centered inside a small reference ball. Let $\chi$ be a smooth radial cutoff supported in this ball and equal to one near its center. Start with
\begin{align}
 B_0&=\curl(0,0,y(1+z^2)\chi),\nonumber\\
 C_0&=\curl(0,0,-x^3\chi/3).
\end{align}
Normalize these fields to $B,C$ in $L^2$. Under reflections of the first and second coordinates, acting on a polar field as $u(x)\mapsto P u(P^{-1}x)$, their respective characters are $(-,+)$ and $(+,-)$. The two occurrences of the axial vorticity make $\st$ reflection invariant.

Let $H$ be the mixed part of the unconstrained $L^2$ gradient of $\st$, evaluated at $B+C$ and subtracting the gradients at $B$ and $C$. With $(\nabla B)_{ij}=\partial_j B_i$ and $\omega_B=\curl B$, variation and integration by parts give
\begin{align}
 H={}&\curl\big[(\nabla B+\nabla B^\top)\omega_C
           +(\nabla C+\nabla C^\top)\omega_B\big]\nonumber\\
      &-(\omega_B\cdot\nabla)\omega_C
        -(\omega_C\cdot\nabla)\omega_B .
 \label{eq:H}
\end{align}
Indeed varying either vorticity moves a curl onto the factor paired with it. Varying the velocity gradient gives a divergence of the vorticity product. In the core the unnormalized fields are $(1+z^2)e_1$ and $x^2e_2$. The argument of the curl in Eq.~\eqref{eq:H} is then $8xz e_1$ and the subtracted terms sum to $4xe_2$. Thus the unnormalized $H$ is $4xe_2$ and $\curl H$ is nonzero. Normalizing $B,C$ multiplies $H$ by a positive factor.

Set
\begin{align}
 A&=\frac{\curl(\curl H)}{\norm{\curl(\curl H)}_2},\nonumber\\
 S_*&=\ip A H=\frac{\norm{\curl H}_2^2}{\norm{\curl(\curl H)}_2}>0 .
\end{align}
Integration by parts proves that the denominator is nonzero. Equivariance of the gradient gives $H$ and $A$ the character $(-,-)$. Hence $A,B,C$ are orthogonal. In a cubic polynomial of the three coefficients, invariance under both reflections requires the three exponents to have the same parity. Since the degree is three, the only possible monomial is the product of all three coefficients. Its coefficient is exactly $\ip A H$, since taking the derivative in the $A$ direction and extracting the mixed term in $B,C$ selects that coefficient.

Take $R$ to be a translate of $B$ in a disjoint ball with a positive gap to all other supports and to the cell boundary. Reflection symmetry gives $\st(R)=0$. Rescaling the derivatives in each cell gives the first equality in Eq.~\eqref{eq:reduction} for vortex stretching. Every field has zero spatial mean since it is a curl of a compactly supported field.

\subsection{A physical filter}
Choose $\eta$ small enough that the double filter does not connect the two balls or neighboring copies of their supports. On each reference ball the filtered flux is again an invariant cubic polynomial. Its mixed coefficient $C_\eta$ can be computed by evaluating the flux at $U=A+B+C$ in reference coordinates. Set $\mu_2=\int z_1^2G(z)\,\dd z>0$. Taylor expansion on this fixed smooth field gives
\begin{equation}
 G_\eta^2U=U+\eta^2\mu_2\Delta U+O(\eta^4).
\end{equation}
The unfiltered energy pairing vanishes. Moreover
\begin{equation}
 \ip{\Delta U}{(U\cdot\nabla)U}=\st(U).
\end{equation}
To see the sign, use $\Delta U=-\curl\omega_U$ and $\curl[(U\cdot\nabla)U]=(U\cdot\nabla)\omega_U-(\omega_U\cdot\nabla)U$. The transport of squared vorticity integrates to zero. Consequently
\begin{equation}
 C_\eta=\eta^2\mu_2 S_*+O(\eta^4)>0
\end{equation}
for every sufficiently small fixed $\eta$. The reflection argument gives an exact sign representation at that filter width. The expansion only establishes that its coefficient does not vanish. Self-adjointness of the filter and derivative scaling give the flux equality in Eq.~\eqref{eq:reduction}.

\subsection{A uniform short-time estimate}
Write $U(y,s)=u(dy,ds)$ on the torus of side $L$, using volume-averaged norms and pairings from now until the end of this section. The viscosity in these coordinates is $\lambda=\nu/d=d\le1$. For $V=U(0)$ each spatial derivative of fixed order has bounded $L^2$ and $L^\infty$ norms, uniformly in $L$, the signs and $t$. For $w=U-V$, the weak equation tested against $V$ and the energy inequality give the relative energy estimate \cite{wiedemann}
\begin{align}
 \tfrac12\norm{w(s)}_2^2
  &+\lambda\int_0^s\norm{\nabla w}^2_2\,\dd r\nonumber\\
 &\le K\int_0^s\big(\norm w_2^2+\norm w_2\big)\,\dd r .
 \label{eq:rel}
\end{align}
Here the two terms bound $-\ip{w}{(w\cdot\nabla)V}$ and $\ip w{\lambda\Delta V-(V\cdot\nabla)V}$, respectively. Taking the supremum up to $s$ and absorbing the quadratic term for small $s$ gives $\norm{w(s)}_2\le K' s$. The estimate extends to the weakly continuous representative by lower semicontinuity.

Next use the fixed test field $H_0=G_\eta^2V$ in the weak equation. The nonlinear remainder is bounded using $\norm{U\otimes U-V\otimes V}_1\le(\norm U_2+\norm V_2)\norm w_2$ and $\norm{\nabla H_0}_\infty\le K$. The viscous remainder uses $\norm{\Delta H_0}_2\le K$. Thus
\begin{align}
 \ip{H_0}{w(\tau)}
 =-\tau\big[\Pi_\eta(V)+\lambda\norm{\nabla G_\eta V}_2^2\big]+O(\tau^2).
 \label{eq:pressure}
\end{align}
Expand the energy about $V$. The only remaining term, $\norm{G_\eta w(\tau)}_2^2/2$, is $O(\tau^2)$. For each fixed torus the spatially smoothed equation permits the integrated energy identity, since the filtered nonlinear derivative and viscous derivative are integrable in $L^2$ after projecting away the pressure. Also $\norm{\nabla G_\eta w}_2\le K_\eta\norm{w}_2$ by convolution. Hence the instantaneous filtered viscous energy loss differs from its initial value by $O_\eta(s)$ uniformly in $L$. Subtracting this loss in the balance and returning to physical variables gives
\begin{equation}
 J_\tau=\frac1{C_\eta\tau}\int_0^\tau\Pi_\eta(U(s))\,\dd s
 =F+O_\eta(\tau).
 \label{eq:transfer}
\end{equation}
The estimate requires only the weak equation and the energy inequality. Its constants depend on the profiles and the filter. Choose $c_\eta$ in Theorem 1 to ensure $|J_\tau-F|\le\epsilon/4$.

\section{Copy complexity of local observables}
We generalize Eq.~\eqref{eq:input} to a class of states with local phase factors. The number of factors needed to represent each term of the observable determines the dependence of the copy count on accuracy and lattice size.

\subsection{An order determined by accessible characters}
Let $i$ run over a periodic lattice of $N=L^{d_s}$ sites in fixed dimension $d_s$. At each site there is an arbitrary hidden label $s_i\in\F_2^D$. A known finite set $H\subset\F_2^D$ contains zero. With $\chi_h(s)=(-1)^{h\cdot s}$ the supplied state is
\begin{equation}
 \ket{\psi_{s,t}}=\frac1{\sqrt N}\sum_i\ket i
      \sum_{h\in H}a_h(t)\chi_h(s_i)\ket h.
 \label{eq:phase}
\end{equation}
The positive real amplitudes are continuously differentiable and bounded away from zero on a fixed compact interval. They satisfy $\sum_h a_h(t)^2=1$. Assume $t$ can be recovered from the vector of probabilities $a_h(t)^2$ by a Lipschitz inverse on its image.

Let the target be an average of a fixed local function translated over all sites. Expand that function in Walsh characters, combine factors at a site by addition modulo two, and collect identical terms up to translation. This gives
\begin{align}
 F(s,t)=b_0(t)+\sum_\gamma\frac{b_\gamma(t)}{N}
          \sum_i\prod_{u\in S_\gamma}\chi_{w_{\gamma,u}}(s_{i+u}) .
 \label{eq:walsh}
\end{align}
The nonempty templates have fixed finite supports $S_\gamma$, nonzero labels $w_{\gamma,u}$ and continuously differentiable coefficients $b_\gamma$ not identically zero. Assume at least one such template remains. Take $L$ large compared to all support diameters.

Let $r(w)$ be the fewest elements of $H$ summing to $w$, or infinity if this is impossible. Compute these numbers by shortest paths on the finite group. Define
\begin{equation}
 r_*=\max_\gamma\sum_{u\in S_\gamma}r(w_{\gamma,u}),
 \qquad q=\lceil r_*/2\rceil .
 \label{eq:length}
\end{equation}
In particular a product of three individual signs at the same site has $r_*=3$ if only single-sign and zero masks are supplied. Adding an accessible pair parity can reduce the order.

\claim{Theorem 2 (local observables)}
If $r_*=\infty$, no finite number of copies achieves all sufficiently small fixed errors for large $L$. Otherwise suppose there is a fixed interior $t_0$ and, for every large $L$, a sign configuration with $|\partial_t F(s,t_0)|\ge c>0$ uniformly. Then for all large $L$ and all sufficiently small $\epsilon>0$,
\begin{equation}
 m_*(F,\epsilon)=\Theta\big(
 \epsilon^{-2}+N^{1-1/q}\epsilon^{-2/q}\big).
 \label{eq:q}
\end{equation}
For fixed, known $t$, discard templates with $b_\gamma(t)=0$. If none remain, the output $b_0(t)$ is known, $m_*=0$, and no order is defined. Otherwise compute the order on the remaining templates. The same rate then holds for finite order when $N\epsilon^2$ is above a sufficiently large constant, without the derivative assumption. Infinite order again implies impossibility. Constants may depend on the templates and the amplitude functions.

\subsection{A measurement on individual copies}
Pair the masks in each template expression arbitrarily, padding an odd number with a zero mask. For a pair with offsets and masks $(u,h),(v,k)$, prepare a control qubit in $(\ket0+\ket1)/\sqrt2$. In branch zero subtract $u$ from the address, and in branch one subtract $v$. Measure the resulting address $I$, uniform on the lattice. On the control and mask registers, measure the Hermitian operator that exchanges $\ket{0,h}$ and $\ket{1,k}$ and vanishes on their orthogonal complement. Its outcome $Z\in\{0,\pm1\}$ satisfies
\begin{equation}
 \E[Z\mid I=i]=a_h(t)a_k(t)\chi_h(s_{i+u})\chi_k(s_{i+v}).
\end{equation}
The two control states remain orthogonal when the offsets coincide, so the same formula holds for $u=v$.

For the $j\le q$ pairs of a given template take $m$ independent copies per pair. Form the estimator
\begin{equation}
 \widehat V=\frac{N^{j-1}}{m^j}
 \sum_{l_1,\ldots,l_j=1}^m
 {\bf1}_{I_{1,l_1}=\cdots=I_{j,l_j}}
 \prod_{a=1}^j Z_{a,l_a}.
 \label{eq:stat}
\end{equation}
Its expectation is the translated template average multiplied by the product of the amplitude factors. In the variance, two summands sharing no samples have zero covariance. When they share $k\ge1$ samples, the product can be nonzero only if all $2j-k$ independent addresses coincide. The combined rescaled absolute moment is at most $N^{k-1}$. Counting overlaps gives
\begin{align}
 \operatorname{Var}(\widehat V)&\le C_j\sum_{k=1}^j N^{k-1}/m^k\nonumber\\
 &\le C'_j(1/m+N^{j-1}/m^j).
\end{align}
The last bound follows since the terms form a geometric progression. Clip estimates to $[-1,1]$ before undoing known amplitude factors. When $t$ is unknown, estimate it to error $O(\epsilon)$ independently using $O(\epsilon^{-2})$ copies in the computational basis, projecting the measured probability vector to a nearest point of the known compact image. The amplitude factors are uniformly bounded away from zero. Chebyshev's inequality and a union bound over a fixed number of templates prove the upper bound in Eq.~\eqref{eq:q}. For known $t$, $N\epsilon^2\ge1$ ensures the second term dominates. The products in Eq.~\eqref{eq:stat} can be evaluated by sorting on the measured address and multiplying the sums within each address, avoiding a loop over $m^j$ tuples. With efficiently computable fixed coefficients and inverse, the processing uses $O(m_*\operatorname{polylog}(N/\epsilon))$ elementary operations apart from supplying the states.

\subsection{Two different lower bounds}
The derivative assumption gives two inputs with a common configuration and a parameter gap of order $\epsilon$ whose outputs differ by more than $2\epsilon$. Uniform continuity of derivatives of the finite coefficient list justifies a common interval of this size. The one-copy state vectors differ by $O(\epsilon)$. The $m$-copy trace distance is then $O(\sqrt m\epsilon)$ by the pure-state formula. Binary testing requires trace distance at least $1/3$, giving $m=\Omega(\epsilon^{-2})$.

For the second term fix a maximal-order template $S$ and a value of $t$ with its coefficient $b\ne0$. Select $B\asymp N$ translates of $S$ with pairwise distances greater than all template diameters, possible by packing at fixed spacing. On each of these blocks independently choose the labels with probabilities
\begin{equation}
 P_\pm(s_S)=2^{-D|S|}\left(1\pm\delta\prod_{u\in S}
                       \chi_{w_u}(s_u)\right).
 \label{eq:bias}
\end{equation}
Remaining sites have uniform independent labels. Since an observable term cannot reach two blocks, its expectation vanishes unless its character equals the selected character of exactly one block. In particular a term reaching an outside site vanishes by independence. Each selected block is counted once, as any fixed finite support has trivial translation stabilizer on all sufficiently large tori. The collected translates give mean $b_0\pm\delta b B/N$ for $F$. Each independent block or outside site changes the average by at most $C/N$ when resampled. The martingale of conditional expectations revealing the independent blocks and sites has $O(N)$ increments of size at most $C/N$. Their orthogonality gives variance $O(1/N)$ under either law. For $\delta=C'\epsilon\le1/2$ with $C'$ sufficiently large and $N\epsilon^2$ above a fixed constant, both laws concentrate with probability at least $0.95$ on opposite sides of $b_0$, each at distance greater than $\epsilon$. For each draw from a prior, all copies encode the same hidden input.

Run the estimator on three independent batches and compare the median with $b_0$, orienting the test according to the sign of $b$. Conditional on any input, the median is accurate with probability at least $20/27$. Under either prior the probability of correct classification is therefore at least $0.95(20/27)=19/27$. Coding the decisions as $\pm1$ gives a difference of at least $22/27$ between the two mean decisions. In the following argument $m$ denotes the total number of copies used by the test. The factor of three does not affect the asymptotic lower bound.

\subsection{Distinguishing the two mixtures by joint measurements}
A basis string $v$ of $m$ ordered slots specifies addresses and masks. Denote its unsigned amplitude by $c_v$ and its total parity vector by $P(v)$, summing masks at each address in $\F_2^D$. Within each selected block record the coset of $P(v)$ modulo the subgroup $\{0,w\}$ generated by the full block character. In each coset choose a representative of minimum total mask length, breaking ties consistently. Write $\sigma(v)$ for all these representatives and all outside parities, and $E(v)$ for the set of blocks where the realized parity is the other coset element.

The total lengths of the two elements of any such coset sum to at least $r_*$ by concatenating expressions for their masks. Thus a block in $E(v)$ uses at least $q$ slots. The two mean density matrices have entries
\begin{equation}
 c_v c_{v'}{\bf1}_{\sigma(v)=\sigma(v')}
       (\pm\delta)^{|E(v)\triangle E(v')|}.
 \label{eq:matrix}
\end{equation}
This follows from the two nonzero Walsh coefficients of Eq.~\eqref{eq:bias}. In the ungenerated case no possible pair of strings can differ by the selected character on a block, so the two mean states coincide exactly for every $m$, proving the impossibility assertion.

For finite $r_*$, take environmental states
\begin{equation}
 e_0^\pm=\ket0,\qquad e_1^\pm=\pm\delta\ket0+
                         \sqrt{1-\delta^2}\ket1.
\end{equation}
The following vectors purify the two states in Eq.~\eqref{eq:matrix}.
\begin{equation}
 \ket{\Phi_\pm}=\sum_v c_v\ket v\ket{\sigma(v)}
        \bigotimes_{b=1}^B e_{{\bf1}_{b\in E(v)}}^\pm .
\end{equation}
Their overlap is $\E_{c_v^2}(1-2\delta^2)^{|E(v)|}$, at least $1-2\delta^2\E |E(v)|$. Under $c_v^2$ the slot addresses are independent and uniform. Using $1-x^2\le2(1-x)$ for the pure overlap $x$, partial trace and a union bound over sets of $q$ visits give
\begin{align}
 D_{\rm tr}&\le 2\delta\sqrt{\E |E(v)|}\nonumber\\
 &\le 2\delta\sqrt{B\binom m q(|S|/N)^q}
 \le C\delta\sqrt{m^q/N^{q-1}} .
 \label{eq:dist}
\end{align}
For the single-site cubic example $q=2$ and $B=N$. If $n_i$ slots visit site $i$, then $2|E(v)|\le\sum_i n_i(n_i-1)$. Each ordered pair of distinct slots has coincident addresses with probability $1/N$. Thus $D_{\rm tr}^2\le 2\delta^2m(m-1)/N$. This estimate keeps the small bias even for strings with repeated addresses.

The test requires $D_{\rm tr}\ge 11/27$. Combining this with the upper bound on $D_{\rm tr}$ gives $m=\Omega(N^{1-1/q}\epsilon^{-2/q})$. When $N\epsilon^2$ is bounded by a constant, the second term in Eq.~\eqref{eq:q} is at most a constant multiple of the first. This completes the proof of Theorem 2.\done

\subsection{Known amplitudes at high precision}

\claim{Corollary 2.1 (the discrete regime)}
Fix a known $t$ and suppose the remaining templates in Eq.~\eqref{eq:walsh} are nonempty and generated by $H$. For all large $N$ and $0<\epsilon\le N^{-1/2}$, put
\begin{equation}
 R_\epsilon=\min\{N,(N\epsilon^2)^{-1}\}.
\end{equation}
Then, even allowing joint measurements,
\begin{equation}
 m_*(F,\epsilon)=\Theta\big(N[1+\log R_\epsilon]\big).
 \label{eq:fine}
\end{equation}
For $\epsilon\ge N^{-1/2}$ up to a small constant, the rate in Eq.~\eqref{eq:q} holds without a derivative condition. Thus the cost saturates at order $N\log N$ near accuracy $1/N$. The coupon-collection scale \cite{coupon} arises here for prediction of a single scalar.

\pf Write $H'=H\setminus\{0\}$, $h_0=|H'|$, $a_*=\min_h a_h$, $\rho=2a_*^2/h_0$, $d_0=\max_\gamma |S_\gamma|$ and $A_0=\sum_\gamma|b_\gamma|$. After measuring the site, choose $h\in H'$ uniformly. Apply a diagonal success operator with entries $a_*/a_0$ and $a_*/a_h$ on $0,h$, zero elsewhere. Its success probability is $2a_*^2$. On success, interference in the plus and minus basis reveals $\chi_h$ without error.

Draw a Poisson number of shots with mean $\lambda$. Counts of successful reads for different site-mask pairs are independent Poisson variables of mean $\rho\lambda/N$, by thinning. Each pair is missing with probability $p=e^{-\rho\lambda/N}$. Retain a translated term only if every mask in $H'$ was read at each site of its support, and divide its signed value by the retention probability $(1-p)^{h_0|S_\gamma|}$. This recovers the mean exactly since all required characters are generated. For $d_0h_0p\le1/2$ the variance of a single reweighted sign is at most $2d_0h_0p$. Disjoint supports give independent terms, and any translate intersects at most $d_0^2$ translates of any other template. Cauchy--Schwarz bounds the variance of the full estimator by $2d_0^3 h_0 A_0^2p/N$.

Take $C=\max\{e,2d_0h_0,24d_0^3 h_0 A_0^2,12h_0\}$ and $\lambda=(N/\rho)\log(CR_\epsilon)$. For $\epsilon\ge 1/N$ the variance is at most $\epsilon^2/12$. For smaller $\epsilon$ we recover all mask values, which fails with probability at most $Nh_0p\le1/12$. In either case, declare failure if the Poisson draw exceeds $\lceil2\lambda\rceil$. This increases the failure probability by at most $1/\lambda$. This proves the upper bound.

For the converse choose a local assignment on which changing one site changes $NF$ by a fixed nonzero amount $2c>0$. Such a change exists because the distinct translated Walsh terms are orthogonal and a nonzero term contains that site after translation. If no single-site change affected $F$, all configurations would give the same output. The change depends only on its fixed finite neighborhood, independent of $N$ on sufficiently large tori. Repeat the neighborhood at $B\ge bN$ disjoint, sufficiently separated locations and freeze all sites except the centers. For instance, for supports of maximum lattice diameter $D_0$ in the maximum norm, spacing $2D_0+1$ allows $b=(4D_0+2)^{-d_s}$ for large $L$. We obtain
\begin{equation}
 F=f_0+\frac{c}{N}\sum_{j=1}^B x_j,\qquad x_j\in\{1,-1\}.
\end{equation}
The two normalized local vectors $v_+,v_-$ have $\kappa=1-\langle v_+|v_-\rangle>0$ since generated characters distinguish the two labels.

Following the coherent Poissonization in Lemma 9 of Ref.~\cite{naik}, we give the estimator the state
\begin{equation}
 \ket{\Phi_x}=e^{-\lambda/2}
 \bigoplus_{r\ge0}\frac{\lambda^{r/2}}{\sqrt{r!}}
 \ket{\psi_{x,t}}^{\otimes r},\qquad \lambda=2m+40.
\end{equation}
Measuring $r$ supplies at least $m$ copies except with probability at most $4/\lambda\le1/10$. Hence there is an estimate $\widehat S$ of $S=\sum_jx_j$ within $\Delta=N\epsilon/c$ with probability at least $3/5$. The vectors $\ket{\Phi_x}$ have inner products $\exp[-\lambda\kappa\,{\rm dist}_{\rm Ham}(x,x')/N]$. By equality of Gram matrices they can equivalently be represented as products of $B$ binary pure states with local vector overlap $s=e^{-\lambda\kappa/N}$. Write $\rho_\pm$ for the two local density matrices.

Take independent uniform $x_j$ and $h=1/(3\max\{1,\Delta\})$. Success implies
\begin{equation}
 \Re\,\E e^{ih(\widehat S-S)}
 \ge \tfrac35\cos(1/3)-\tfrac25>1/8 .
\end{equation}
For any measurement $M$ of $\widehat S$, the operator $\int e^{ihy}M(\dd y)$ is a contraction, by dilation to a projective measurement. Therefore
\begin{align}
 \left|\E e^{ih(\widehat S-S)}\right|
 &\le\left\|\frac{e^{-ih}\rho_++e^{ih}\rho_-}{2}\right\|_1^B\nonumber\\
 &=(1-s^2\sin^2 h)^{B/2}.
 \label{eq:charbound}
\end{align}
Indeed the uniform signed average factors, and the squared trace norm of a two-dimensional matrix $Z$ is $\tr(Z^\dagger Z)+2|\det Z|$. Here the two terms are $(1+s^2\cos(2h))/2$ and $(1-s^2)/2$. Using $\sin h\ge2h/\pi$ yields
\begin{equation}
 m\ge\frac{N}{4\kappa}
 \log\left(\frac{2b\min\{1,c^2\}}{9\pi^2\log 8}R_\epsilon\right)-20.
\end{equation}
Finally, applying Theorem 2 at accuracy $C'/\sqrt N$ for a sufficiently large fixed $C'$ gives $\Omega(N)$ for all finer accuracies by monotonicity. This linear lower bound controls the range in which the logarithmic estimate is small or negative.\done

In the instantaneous fluid example with known $t$, take $Y_i=Z_i=1$ and vary $X_i$. Then $B=N$, $c=\sqrt{1-t^2}$, and $\kappa=(1+t)/2$. The upper bound applies to all configurations. At $\epsilon\ll N^{-1/2}$, allowing the additional continuous uncertainty in $t$ changes the rate through the first term of Eq.~\eqref{eq:copies}.

\subsection{A complete criterion for unknown amplitudes}

\claim{Corollary 2.2 (dependence on the parameter)}
Suppose $t$ is unknown under the assumptions of Eq.~\eqref{eq:phase}. For finite order, the derivative hypothesis of Theorem 2 holds exactly when at least one collected coefficient, including $b_0$, is nonconstant. If every coefficient is constant, the known-parameter rates, including Eq.~\eqref{eq:fine}, still hold.

\pf A nonconstant coefficient has a nonzero derivative at some interior point. For $b_0$ take the average of $\partial_t F$ over independent uniform labels. For a nonempty template use the two block priors of Eq.~\eqref{eq:bias}, with $\delta=1/2$ and the chosen derivative evaluated at that point. The mean derivatives are $b_0'\pm b_\gamma' B/(2N)$, one of which has absolute value at least $|b_\gamma'| B/(2N)$. In both cases some configuration realizes the required lower bound. The reverse implication is immediate.

Assume some nonempty template is present and all coefficients are constant. The lower bound follows by fixing $t$. The upper bound above $N^{-1/2}$ follows from the measurement of Eq.~\eqref{eq:stat}. At finer errors, there is enough budget for $O(N)$ independent calibration shots to estimate all amplitudes to absolute error $\xi/\sqrt N$ with probability $0.99$, for any fixed small $\xi>0$. This follows by measuring the masks, using the positive lower bound on the amplitudes. Abort if any estimate is less than half the known lower bound. Insert the estimated amplitudes $\widehat a$ in the diagonal filter of Corollary 2.1, with numerator $\min_h\widehat a_h$. Conditional on good calibration the success probability is bounded below by a fixed positive constant. The conditional error probability on a successful read is
\begin{equation}
 \frac{(r_0-r_h)^2}{2(r_0^2+r_h^2)}
 =O(\xi^2/N),\qquad r_h=a_h/\widehat a_h .
\end{equation}
Only the first successful read at each required site is retained, for a total of $O(N)$ reads. For sufficiently small $\xi$, a union bound gives conditional probability at most $0.01$ of any sign error among these reads.

To avoid needing the unknown retention probability, use a separate independent Poisson batch for each mask occurrence in each template expression. Each batch has mean $C N(1+\log R_\epsilon)$, and the total number of batches is fixed. Omit the zero masks used for padding. For an occurrence at offset $u$, use the first successful read at site $i+u$ for anchor $i$. For each occurrence we use its specified mask rather than drawing a random one. Conditional on calibration, successes are independent across anchors by Poisson thinning, and their probabilities are independent of the hidden signs. Call an anchor complete for a template if every required mask was read at its assigned site. Conditional on their number $K$, the complete anchors form a uniformly random subset of the lattice. Their missing fraction has expectation at most $p=\zeta/R_\epsilon$ for any fixed small $\zeta>0$ by taking $C$ large.

For $\epsilon\ge1/N$, estimate each translated average by its sample mean on complete anchors. In the coupled calculation with exact signs the mean is unbiased given $K>0$. Its variance for $K\ge N/2$ is at most
\begin{equation}
 \frac{N-K}{K(N-1)}\le \frac{4(N-K)}{N^2}
\end{equation}
by sampling without replacement. Thus $\Pr(K<N/2)\le2p$, and the variance contribution on the other event is at most $4p/N=4\zeta\epsilon^2$. For $\epsilon<1/N$ the chance of any missing anchor per template is at most $Np=\zeta$. Chebyshev's inequality, a union bound over the fixed templates, and truncation at twice the total mean batch size finish the proof.\done

If no nonempty templates remain, a known or constant $b_0$ costs zero copies. A nonconstant $b_0$ at unknown $t$ costs $\Theta(\epsilon^{-2})$ by the same two-input and calibration arguments.
\subsection{Varying the observable}
At a prescribed accuracy, terms with sufficiently small coefficients can be omitted. Fix the list of templates, with support sizes and diameters bounded independently of $N$ and $\epsilon$. If the sum of the absolute values of discarded coefficients is uniformly at most $\epsilon/4$, the surviving templates suffice at accuracy $3\epsilon/4$. In the other direction, for any particular generated character of length $r$ with coefficient $b\ne0$, set $q_b=\lceil r/2\rceil$. Choose $\delta=3N\epsilon/(B|b|)$ in Eq.~\eqref{eq:bias} with $B$ disjoint blocks of its shape. If this is at most $1/2$ and $N\epsilon^2$ exceeds the bounded-differences threshold, the argument yields
\begin{equation}
 m=\Omega\!\left(N^{1-1/q_b}(|b|/\epsilon)^{2/q_b}\right).
\end{equation}
This estimate holds at fixed $t$ for bounded template sizes and a fixed bound on the sum of absolute coefficients. A term that determines the asymptotic exponent may therefore be negligible at a given accuracy. For a continuum observable, any error in the reduction to a finite template must also be included in the error bound.

\section{Estimating fluid transfer from the amplitude state}
For Eq.~\eqref{eq:input} use $D=3$ and $H=\{0,e_1,e_2,e_3\}$. Equation~\eqref{eq:reduction} has one nonconstant coefficient. The order is three and $q=2$. The all-positive configuration satisfies the derivative condition. The probability of observing $\ket1$ in the local register is $(1+t)/4$, which determines $t$. Thus Theorem 2 proves Eq.~\eqref{eq:copies} at $\tau=0$. For the time average, Eq.~\eqref{eq:transfer} permits estimating $F$ to $3\epsilon/4$ for the upper bound. Any algorithm for $J_\tau$ would conversely estimate $F$ to $5\epsilon/4$, giving the lower bound. For known $t$, the same reduction transfers the rates of Corollary 2.1 to $J_\tau$ under the same window condition. Constant changes in $\epsilon$ preserve the rates, which agree up to constants at the transition.

Measure the address in the computational basis. In the four-dimensional local register, use the orthonormal basis consisting of the two pairs $(\ket0\pm\ket1)/\sqrt2$ and $(\ket2\pm\ket3)/\sqrt2$. For an outcome in the first pair, set $(U,V)=(\pm1,0)$ with the observed sign. For the second pair, set $(U,V)=(0,\pm1)$. Conditional on address $i$ their means are $\alpha X_i/2$ and $\beta Y_iZ_i/2$. For two independent shots with the same address the statistic $4U_1V_2$ has conditional mean $\alpha\beta X_iY_iZ_i$. Using two batches as in Eq.~\eqref{eq:stat} removes any need to estimate $t$ separately for this output. For the variance calculation, let $m$ denote the number of shots in each batch, so the estimator uses $2m$ copies in total. The estimator is
\begin{equation}
 \widehat F=\frac{4N}{m^2}\sum_{a,b=1}^m
 {\bf1}_{I_a=I_b'}U_a V_b' .
\end{equation}
A single rescaled pair has second moment $N(4-t^2)$ because $\E[U^2\mid i]=(1+\alpha^2)/4$ and $\E[V^2\mid i]=(1+\beta^2)/4$. For two pairs sharing the first or second sample, the corresponding product moments are $\beta^2(1+\alpha^2)$ or $\alpha^2(1+\beta^2)$. Counting these overlaps gives the exact identity
\begin{align}
 m^2\operatorname{Var}(\widehat F)
 &=N(4-t^2)-F^2\nonumber\\
 &\quad +2(m-1)(2-t^2-F^2).
 \label{eq:variance}
\end{align}
In particular $m\ge\max(24/\epsilon^2,\sqrt{24N}/\epsilon)$ shots per batch suffice for the instantaneous target by Chebyshev's inequality.

To verify the two-input statement of Theorem 1, let $h$ be the fraction of sites where at least one sign differs between the two configurations. The squared Euclidean difference of the two state vectors is at least $c h$ and also at least $c|t-t'|^2$ by the amplitude of register 1. Their real overlap is bounded below by $-1/2$ by the common reference of squared norm $1/4$. The trace distance therefore controls the Euclidean difference up to a constant factor. In particular,
\begin{equation}
 |F-F'|\le C(|t-t'|+h)\le C'D_{\rm tr}(\psi,\psi').
\end{equation}
A gap exceeding $2\epsilon$ between any two $J_\tau$ values forces an $F$ gap exceeding $3\epsilon/2$. For two known pure states the trace distance of the $m$-copy inputs is $\sqrt{1-(1-D_{\rm tr}^2)^m}$. Thus $O(\epsilon^{-2})$ copies suffice for any specified pair by optimal binary testing, completing Theorem 1.\done

At fixed accuracy, providing the classical list of signs $X_i$ removes the factor $\sqrt N$ from the worst-case copy count. Measure the address $i$ and interfere components 2 and 3. Multiply the resulting signed outcome $V$ by $X_i$. The sample mean of $X_i V$ estimates $\beta N^{-1}\sum_i X_iY_iZ_i/2$. A separate estimate of $t$ supplies $2\alpha$. The two-input bound along the continuous parameter remains valid, so this uses the optimal $\Theta(\epsilon^{-2})$ copies with side information. The cost of supplying that classical list is separate.

Direct access to the four coefficients of a uniformly sampled cell also permits a classical estimate. The product of the last three coefficients has expectation $F$ and bounded variance, so $O(\epsilon^{-2})$ independent samples suffice. The copy lower bound applies only when the amplitude states are the sole source of information about the field.

\section{General criteria for scalar prediction}
For a finite set of candidate inputs, the Gram matrix and the corresponding observable values determine the optimal success probability. We derive an exact optimization problem and a spectral bound that require no assumption about locality. Both criteria take the observable values as given and exclude the cost of computing them.

\subsection{An exact test}
Consider $n$ candidate pure states $\ket{\psi_i}$ with real labels $f_i$. Define the $m$-copy Gram matrix $G_{ij}=\langle\psi_i|\psi_j\rangle^m$ using entrywise powers, with all entries one for zero copies. Let $\mathcal Y=\{f_i-\epsilon\}_{i=1}^n$. The maximum worst-case success probability at additive accuracy $\epsilon$ is the maximum of $v$ subject to
\begin{align}
 X_y&\succeq0,\qquad \sum_{y\in\mathcal Y}X_y=G,\nonumber\\
 \sum_{y\in\mathcal Y:|y-f_i|\le\epsilon}(X_y)_{ii}&\ge v
 \qquad (1\le i\le n).
 \label{eq:sdp}
\end{align}
To restrict the output alphabet to $\mathcal Y$, round any estimate covered by one or more success intervals to the largest of their left endpoints. The rounded estimate still lies in every interval that contained the original estimate. If there is no covering interval, take any endpoint. For the matrix $V$ with columns $\ket{\psi_i}^{\otimes m}$ and a measurement $\{M_y\}$ set $X_y=V^\dagger M_yV$. Conversely, factor $V=U\sqrt G$ and take $M_y=U G^{-1/2}X_yG^{-1/2}U^\dagger$ on the span, extending by an arbitrary measurement on its complement. Inverses act on the support and $0\le X_y\le G$ ensures exact recovery.

This use of Gram matrices is related to formulations of state conversion \cite{lee}. For mixed states take as columns $V_{i,l}=\sqrt{\rho_i^{\otimes m}}\ket l$ over a basis $\{\ket l\}$. Replace each diagonal element in Eq.~\eqref{eq:sdp} by the sum over its diagonal block at $i$. The resulting problem can be much larger than the $n$-dimensional Gram program for pure states.

The test supplies lower bounds from finite subfamilies. Classical side information partitions the candidate list, and one can take the largest required copy count over compatible lists. A finite net also gives an upper bound with slack. Suppose every pure candidate in a continuous family lies within one-copy trace distance $\delta$ of a representative, with an observable discrepancy at most $\eta$. An estimator on the representatives with success $v$ extends at error $\epsilon+\eta$ with success at least $v-\sqrt m\,\delta$. This follows by the product-state distance formula. The mixed-state variant has the conservative loss $m\delta$ by telescoping.

\subsection{A spectral criterion}
Given a prior $p$, let $G_p=\sqrt{\diag p}\,G\sqrt{\diag p}$ have eigendecomposition $U\diag(\lambda)U^\dagger$. For real labels $g_i$ set
\begin{equation}
 B_m(p,g)=\frac12\sum_{a,b}\frac{(\lambda_a-\lambda_b)^2}
 {\lambda_a+\lambda_b}|(U^\dagger\diag(g)U)_{ab}|^2 ,
 \label{eq:bayes}
\end{equation}
with a zero summand for zero denominator. For $h>0$ form any real factorization
\begin{equation}
 K_h(i,j)=e^{-(f_i-f_j)^2/(2h^2)}=\sum_k g_k(i)g_k(j).
\end{equation}
Define $\mathcal B_m(h)=\max_p\sum_k B_m(p,g_k)$. The summed quadratic expressions depend only on $K_h$. As shown below, the objective is concave in $p$.

\claim{Proposition 3 (spectral test)}
For prediction at accuracy $\epsilon$ and confidence $2/3$,
\begin{align}
 \mathcal B_m(\epsilon)\le (1-e^{-1/2})/3
 &\ \Longrightarrow\ m_*\le m,\nonumber\\
 m_*\le m\ &\ \Longrightarrow\
 \mathcal B_{101m}(8\epsilon)<0.031 .
 \label{eq:diagnosis}
\end{align}
The test also holds with mixed states, using columns $V_{i,l}$ as above, scaling each column by $\sqrt{p_i}$, and assigning all columns with index $i$ the same label. The prior remains on the original candidates.

\pf We first prove that Eq.~\eqref{eq:bayes} is the optimal Bayes squared error for $g$. Write $W$ for the prior-weighted column matrix, $R=WW^\dagger$ and $D=W\diag(g)W^\dagger$. This calculation uses the scalar Bayesian moment equation \cite{personick,mac}. If the first moment of a measurement is $X$, its second moment is at least $X^2$ since $\sum_y (yI-X)M_y(yI-X)\succeq0$. A projective measurement of $X$ attains equality. The Bayes risk is therefore the minimum over Hermitian $X$ of
\begin{equation}
 \sum_i p_i g_i^2-2\tr(DX)+\tr(RX^2)
\end{equation}
with the minimum attained when $RX+XR=2D$. In the singular vector basis of $W$ the entries of $D$ are $\sqrt{\lambda_a\lambda_b}(U^\dagger\diag(g)U)_{ab}$ on the support. Substitution and symmetrization yield Eq.~\eqref{eq:bayes}, retaining the null directions in the first term. This is one quarter of the symmetric logarithmic derivative quantum Fisher information of $G_p$ generated by $\diag(g)$, consistent with the convex roof of variance \cite{yu}. Its concavity here follows directly by taking an infimum of linear risks in the original prior.

The pretty good measurement (PGM) \cite{montanaro} has effects given by outer products of the columns of $R^{-1/2}W$ on the support. Its prior-weighted joint law of input label $i$ and reported label $j$ equals $|(\sqrt{G_p})_{ij}|^2$. In the mixed version this formula holds on refined indices before summing over the internal labels. On reporting $g_j$ the mean squared error is the squared Hilbert--Schmidt norm of the commutator of $\sqrt{G_p}$ and $\diag(g)$, namely
\begin{equation}
 C_m(p,g)=\sum_{a,b}(\sqrt{\lambda_a}-\sqrt{\lambda_b})^2
 |(U^\dagger\diag(g)U)_{ab}|^2.
\end{equation}
Since $(s+t)^2/(s^2+t^2)\in[1,2]$ for nonnegative $s,t$ not both zero,
\begin{equation}
 B_m(p,g)\le C_m(p,g)\le2 B_m(p,g).
 \label{eq:pgm}
\end{equation}
The PGM is independent of the labels $g$. In particular, although the optimal scalar measurements need not commute, a single measurement satisfies Eq.~\eqref{eq:pgm} for every feature coordinate.

Apply this guarantee simultaneously to the feature coordinates of $K_\epsilon$. The feature loss on failure is at least $2(1-e^{-1/2})$. For each prior the PGM therefore has average failure at most $\mathcal B_m(\epsilon)/(1-e^{-1/2})$. The finite-dimensional minimax theorem applied to the compact convex sets of measurements with outputs among the $f_i$ and of priors gives one measurement with that worst-case bound. The argument need not select the PGM of a maximizing prior.

Conversely, repeat a successful estimator on 101 independent batches and take the median. Its failure probability is at most $e^{-101/18}$ by Hoeffding's inequality. Embed its real estimate in the Gaussian kernel at scale $8\epsilon$, projecting onto the span of the candidate feature vectors if necessary. Such an embedding exists for all real outputs, for example as the pair of cosine and sine functions in $L^2$ of a centered Gaussian of variance $(8\epsilon)^{-2}$. The squared feature loss on success is at most $1/64$ by $1-e^{-x}\le x$, and the loss on failure at most 4. Every scalar Bayes risk is bounded by its achieved coordinate error. Summing and taking the worst prior gives $\mathcal B_{101m}(8\epsilon)\le 1/64+4e^{-101/18}<0.031$.\done

\begin{table}[tbp]
\caption{Checks on one cell. The last column is the absolute unfiltered pairing. The first row retains aliased modes.}
\label{tab:fluid}
\begin{ruledtabular}
\begin{tabular}{lrrrr}
Grid & $\st$ & Variation & $\Pi$ & Energy residual\\
\hline
$48^3$ raw &71.6960&72.3130&0.048610&$6.65\times10^{-4}$\\
$48^3$ &72.9560&72.9560&0.053597&$5.79\times10^{-17}$\\
$96^3$ &72.2715&72.2715&0.048982&$7.34\times10^{-17}$\\
\end{tabular}
\end{ruledtabular}
\end{table}

\section{Numerical checks and limitations}
We evaluated Eq.~\eqref{eq:bayes} and the PGM risk from both the physical states and the Gram matrix on $36$ random complex pure-state ensembles. The largest discrepancy was below $10^{-13}$. We enumerated both vectors of signed address counts to check Eq.~\eqref{eq:variance}. We used $\alpha=(1+2u-u^2)/(1+u^2)$ and $\beta=(1-2u-u^2)/(1+u^2)$ for $u=1/12,1/10,1/8$, so $t=\alpha^2-1$. For these parameter choices the probabilities of the signed counts are rational. The mean and variance agreed exactly for all $36$ combinations with $N\in\{1,2,3,5\}$ and $m\in\{1,2,3\}$.

For $N=2$, $t=3/8$, $\delta=0.37$, three signs per site and three copies, we formed the two mean states of Eq.~\eqref{eq:matrix} directly over all $64$ inputs. The full $512$-dimensional calculation and the coset calculation gave trace distance $0.3312158241$ with discrepancy below $10^{-13}$. For $k=5$ independent signs per site, take zero and single-bit masks, $a_1^2=(1+t)/(k+1)$, $a_2^2=(1-t)/(k+1)$, and all remaining squared amplitudes $1/(k+1)$. The target character uses all five signs. At the same $t,\delta$ and $N=4$ the mean states coincide through two copies. Their trace distance at three copies is $0.0238194$, with the first bound in Eq.~\eqref{eq:dist} equal to approximately $0.0954247$.

Direct singular-value calculations on the binary product representation verify Eq.~\eqref{eq:charbound} to within $10^{-13}$ for $N=8$, $B=1,\ldots,6$, $\kappa=1/2$, $\lambda\in\{3,7,23\}$ and $h\in\{1/51,1/6,1/3\}$. These $54$ parameter choices test the identity independently of success amplification.

We tested the fluid identity on a ball of radius one in a periodic box of side three. The cutoff $(1-|x|^6)_+^{12}$ has the required low-order jets at the center. We used a symmetric average over the six neighbors at distance $1/16$. To avoid aliasing in the integrated triple products, we retained only Fourier modes whose indices in each coordinate had absolute value less than one third of the grid length when constructing $A,B,C$. Table~\ref{tab:fluid} compares direct vortex stretching of $A+B+C$ to the mixed variation. On the $48^3$ grid we evaluated all eight sign combinations and multiplied each result by the product of the three signs. The spread was below $5.1\times10^{-12}$ in the diagnostics. Without truncation the two stretching calculations differed by about $0.62$, and the unfiltered energy pairing was nonzero. The calculations test the instantaneous identities on a grid and do not address time evolution.

\section{Discussion}
For the initial fields considered here, the signs in a single cell enter the energy transfer through one cubic term. The two local measurements give access to $X_i$ and $Y_iZ_i$ through their conditional means. Matching addresses across the two batches recovers the cubic term in expectation. The lower bound shows that a collective measurement cannot improve the resulting dependence on $N$ or $\epsilon$. At finer accuracy the role of the amplitude parameter depends on whether it changes the observable. If it enters only the encoding, calibration preserves the known-amplitude rate. The short-time estimate controls the difference between the averaged flux and the initial cubic observable uniformly in the number of cells. At longer times, advection and the nonlocal pressure can couple distinct cells. The initial cubic representation gives no bound on the number of signs that may enter the flux at those times.

\section*{Data and code availability}
The supplementary material contains the Lean proofs and the code for the numerical checks. No external data are required.

\section*{AI use and formal verification}
Under the explicit direction and strict supervision of the human authors, the AI model GPT-6.3 Astra assisted with theoretical derivations, proofs of theorems, numerical experiments, and the writing of this manuscript. Selected results were formally verified in Lean~4. The authors take full responsibility for the accuracy, originality, completeness, and reproducibility of the research and for the final content of the manuscript.

\end{document}